\documentclass[11pt,a4paper]{book}

\usepackage{amsmath,amssymb,amsthm}
\usepackage{eucal,mathrsfs}
\usepackage{graphicx}
\usepackage[implicit=false]{hyperref}

\catcode`\@=11

 \def\@normalsize{\@setsize\normalsize{13pt}\xipt\@xipt
   \abovedisplayskip 11pt plus3pt minus6pt
   \belowdisplayskip \abovedisplayskip
   \abovedisplayshortskip \z@ plus3pt
   \belowdisplayshortskip 6.6pt plus3.5pt minus3pt}

 \def\small{\@setsize\small{12pt}\xipt\@xipt
   \abovedisplayskip 10pt plus2pt minus5pt
   \belowdisplayskip \abovedisplayskip
   \abovedisplayshortskip \z@ plus3pt
   \belowdisplayshortskip 6pt plus3pt minus3pt
   \def\@listi{\topsep 6pt plus 2pt minus 2pt
     \parsep 3pt plus 2pt minus 1pt
     \itemsep \parsep}}

 \def\footnotesize{\@setsize\footnotesize{10pt}\ixpt\@ixpt
   \abovedisplayskip 8pt plus 2pt minus 4pt
   \belowdisplayskip \abovedisplayskip
   \abovedisplayshortskip \z@ plus 1pt
   \belowdisplayshortskip 4pt plus 2pt minus 2pt
   \def\@listi{\topsep 4pt plus 2pt minus 2pt
      \parsep 2pt plus 1pt minus 1pt
      \itemsep \parsep}}

 \def\scriptsize{\@setsize\scriptsize{9.5pt}\viiipt\@viiipt}
 \def\tiny{\@setsize\tiny{7pt}\vipt\@vipt}
 \def\large{\@setsize\large{14pt}\xiipt\@xiipt}
 \def\Large{\@setsize\Large{18pt}\xivpt\@xivpt}
 \def\LARGE{\@setsize\LARGE{22pt}\xviipt\@xviipt}
 \def\huge{\@setsize\huge{25pt}\xxpt\@xxpt}
 \def\Huge{\@setsize\Huge{30pt}\xxvpt\@xxvpt}

\def\section{\@startsection {section}{1}{\z@}%
{-1.5\baselineskip plus-1pt minus-3pt}{1\baselineskip plus1pt minus2pt}%
{\centering\normalsize\bf}}
\def\subsection{\@startsection{subsection}{2}{\z@}%
{-1\baselineskip plus-1pt minus-2pt}{1\baselineskip plus1pt minus2pt}%
{\normalsize\sc\noindent}}
\def\subsubsection{\@startsection{subsubsection}{3}{\z@}%
{-1\baselineskip plus-1pt minus-2pt}{1sp}{\normalsize\it\noindent}}
\def\paragraph{\@startsection{paragraph}{4}{\z@}%
{1\baselineskip plus1pt minus2pt}{-1em}{\normalsize\it\noindent}}
\let\subparagraph=\paragraph

\def\tableofcontents{\@restonecolfalse\if@twocolumn\@restonecoltrue
\onecolumn\fi\OSIDcont\@starttoc{con}\if@restonecol\twocolumn\fi}

\def\l@section{\@dottedtocline{1}{0em}{.66em}}

\def\thebibliography#1{\section*{{Bibliography}\@mkboth
 {BIBLIOGRAPHY}{BIBLIOGRAPHY}}\footnotesize\rm\list
 {[\arabic{enumi}]}{\settowidth\labelwidth{[#1]}\leftmargin\labelwidth
 \advance\leftmargin\labelsep\usecounter{enumi}}
 \def\newblock{\hskip .11em plus .33em minus -.07em}
 \sloppy\clubpenalty4000\widowpenalty4000
 \sfcode`\.=1000\relax}

\def\ps@myheadings{\let\@mkboth\@gobbletwo
\def\@oddhead{\hfil{\footnotesize\rm\rightmark}\hfil}
\def\@evenhead{\hfil{\footnotesize\rm\leftmark}\hfil}
\def\@oddfoot{\hfil{\footnotesize\sf\artid-\thepage}\hfil}
\def\@evenfoot{\hfil{\footnotesize\sf\artid-\thepage}\hfil}
\def\sectionmark##1{}\def\subsectionmark##1{}}

\def\artid{2650xxx}
\def\DOInumber{10.1142/S12301612xxxxxxxx}
\def\@copyrighthead{\parbox{127mm}{\footnotesize\rm\ \\[6pt]
Open Systems~\& Information Dynamics\\
Vol.~XX, No.~Y~(2026)~\artid~(nn pages)\\
DOI:~\DOInumber\\
\copyright~World Scientific Publishing Company}}

\def\ps@osiD{\let\@mkboth\@gobbletwo
\def\@oddhead{\@copyrighthead}
  \def\@oddfoot{\hfil{\footnotesize\sf\artid-\thepage}\hfil}
  \def\@evenhead{}\let\@evenfoot\@oddfoot}

\long\def\@caption#1[#2]#3{\par\addcontentsline{\csname
  ext@#1\endcsname}{#1}{\protect\numberline{\csname
  the#1\endcsname}{\ignorespaces #2}}\begingroup
    \@parboxrestore
    \small                                        
    \@makecaption{\csname fnum@#1\endcsname}{\ignorespaces #3}\par
  \endgroup}

\newtoks\@stequation

\def\subequations{\refstepcounter{equation}%
\edef\@savedequation{\the\c@equation}%
\@stequation=\expandafter{\theequation}
\edef\@savedtheequation{\the\@stequation}
\edef\oldtheequation{\theequation}%
\setcounter{equation}{0}%
\def\theequation{\oldtheequation\alph{equation}}}%

\def\endsubequations{%
\setcounter{equation}{\@savedequation}%
\@stequation=\expandafter{\@savedtheequation}%
\edef\theequation{\the\@stequation}\global\@ignoretrue}

\def\addcontentsline#1#2#3{%
  \addtocontents{#1}{\protect\contentsline{#2}{#3}{{\footnotesize\sf\artid}}}}

\catcode`\@=12

\makeatletter
\def\@seccntformat#1{\@ifundefined{#1@cntformat}%
{\csname the#1\endcsname\quad}
{\csname #1@cntformat\endcsname}
}
\def\section@cntformat{\thesection.\quad}
\def\subsection@cntformat{\thesubsection.\quad}
\makeatother

\def\thesection{\arabic{section}}
\def\thesubsection{\thesection.\arabic{subsection}}

\def\theequation{\arabic{equation}}

\theoremstyle{plain}

\theoremstyle{definition}

\theoremstyle{remark}

\def\YYMm{\rule{0ex}{4em}}
\newtoks\TITsi
\newtoks\TITsii

\def\title#1{\def\TITs{\LARGE{\raggedright\noindent\YYMm #1%
\vskip8pt\par}}}

\def\author#1{\autMM{#1}\def\LHD{#1}}
\def\and{{\rm\lowercase{and}}}

\def\autMM#1{\TITsii={\vskip10pt\par\normalsize\rm\noindent #1\par}%
\TITsi=\expandafter{\TITs}\edef\TITs{\the\TITsi\the\TITsii}}

\def\address#1{\TITsii={\vskip6pt\par{\footnotesize\sl\noindent #1\par}}%
\TITsi=\expandafter{\TITs}%
\edef\TITs{\the\TITsi\the\TITsii}}

\def\submitted#1{\TITsii={\vskip10pt\par\small\rm\noindent(Submitted: #1)\par}%
\TITsi=\expandafter{\TITs}\edef\TITs{\the\TITsi\the\TITsii}}

\def\headtitle#1{\def\RHD{#1}}
\def\headauthor#1{\def\LHD{#1}}

\def\abst{{\bf Abstract.}}
\def\abstract#1{\TITs
       \vskip15pt\par\noindent
       {\footnotesize{\abst~} #1\vskip3pt\par}
       \markright{\RHD}
       \markboth{\LHD}{\RHD}}

\def\startpaper{%
\cleardoublepage%
\def\theequation{\arabic{equation}}%
\def\thefootnote{\alph{footnote}}%
\thispagestyle{osiD}}

\def\KeyW{{\bf Keywords:}}
\def\KeyWords#1{\vskip3pt\par\noindent{\footnotesize{\KeyW~}#1\vskip3pt\par}}

\def\figOSID#1#2{\centerline{\includegraphics[#2]{#1}}}

\def\ket#1{|\kern0.7pt #1\rangle}
\def\bra#1{\langle #1\kern0.7pt|}
\def\braket#1#2{\langle #1\kern0.7pt|\kern0.7pt #2\rangle}
\def\ketbra#1#2{|\kern0.7pt #1\rangle\langle#2\kern0.7pt|}

\newcommand{\bx}{\mathbf x}
\newcommand{\by}{\mathbf y}
\newcommand{\bX}{\mathbf X}
\newcommand{\bb}{\mathbf b}
\newcommand{\bW}{\mathbf W}
\newcommand{\bw}{\mathbf w}
\newcommand{\bu}{\mathbf u}
\newcommand{\bv}{\mathbf v}
\newcommand{\ba}{\mathbf a}
\newcommand{\bP}{\mathbf P}
\newcommand{\bp}{\mathbf p}
\newcommand{\bQ}{\mathbf Q}

\begin{document}

\startpaper
\title{New view on quantum reference frames and its connection to open systems}
\author{Jarosław K. Korbicz}
\address{Center for Theoretical Physics, Polish Academy of Sciences,
Aleja Lotnik\'ow 32/46, 02-668 Warszawa, Poland}
\submitted{December 25, 2026}
\headauthor{J.K. Korbicz}
\headtitle{New view on quantum reference frames and its connection to GKSL equation}
\abstract{
We present a radically new approach to reference frames in non-relativistic quantum mechanics, based on the stochastic quantization idea of Edward Nelson. Given two uncoupled quantum evolutions, one of interest and one serving as a reference, we construct Nelsonian stochastic processes and use the reference process to push forward the process of interest using stochastic flow of diffeomorphisms, defining a truly quantum reference frame. We examine the conditions when the pushed process is Nelsonian and find that in general it is not. However, for a freely evolving Gaussian packet the process is Nelsonian and we reconstruct the corresponding stochastic Schroedinger equation. Averaging over the noise, we derive under Markovianity assumption the corresponding Gorini-Kossakowski-Lindblad-Sudarshan equation and show decoherence in a certain momentum basis. Our findings show that either one cannot treat the stochastic motion literally or the evolution in a quantum reference frame significantly differs from the Schroedinger equation. 
}

\section{Introduction}
Reference frames are one of the fundamental concept in physics, playing the central role in classical mechanics and in the relativity theory. It is thus natural to ask for their analogues in quantum theory. Surprisingly, the question of how to define reference frames in quantum mechanics is not fully settled yet, with the recent activity fueled by re-visiting the question of gravitation/quantum theory interface. 
The early ideas date back to the works of Aharonov and Susskind \cite{AharonovSusskind} and Aharonov and Kaufherr \cite{AharonovKaufherr} and were later developed by several authors; see \cite{RevModPhys} for a comprehensive review. Recently, a new trend emerged \cite{Brukner} aimed at incorporating reference frame fully quantumly (for other developments see e.g. \cite{Hoehn} and \cite{Glowacki} for a more operational oriented approach). This is by no means a comprehensive of overview of the literature, rather a small, subjective choice. Either approach, however, may be criticized on various grounds. For example in the older approach \cite{RevModPhys}, reference frame is effectively given by a choice of basis in the algebra of symmetry transformations and, despite a frame quantization procedure, may not be regarded 'quantum enough'. On the other hand, the explicitly quantum incorporation \cite{Brukner} suffers from not being universal enough as e.g. description of rotations is problematic due to the lack of a proper operator of the phase/angle.  

Here, we develop yet another approach, radically different from the previous. It must be said from the start that the approach fails -- we could not construct a notion of reference frame that would be both truly quantum and universal. However, it is interesting to see how and where the problem arises. The starting point for this work is a naive question: How does one wavefunction look like from the perspective of another? We approach this question using the old stochastic quantization idea of E. Nelson (see e.g. \cite{Nelson, Nelson_book} and \cite{modernintro} for a modern introduction), which tries to explain/derive Schroedinger equation (SE) for motion of a mass in real space from an underlying, hypothetical stochastic motion. The idea has been criticized from various angles, including by its creator himself, most notably for allowing for a non-local influence \cite{Nelson_book}  and not exactly reconstructing SE \cite{Wallstrom}. Setting those issues apart, we examine if the stochastic motion can be treated literally and one can use one motion as a reference for another, just like it is done in classical mechanics. We show that in general it is not possible, at least not if one insists that the evolution in so defined quantum frame should be described by SE (or its variant the stochastic Schroedinger equation SSE). We identify the specific conditions on the reference dynamics when one can nevertheless obtain stochastic Schroedinger dynamics and examine in detail one of the examples -- freely evolving Gaussian packet. The example exhibits a rich and complicated interplay between the reference and observed dynamics, including e.g. effects of the reference wavepacket spreading. Performing averaging over the stochastic noise, we derive under an additional assumption, the corresponding master equation in the GKLS form. It shows, among other effects, momentum decoherence due to the random kicks from the reference. Our approach is fully dynamical, unlike the majority of the existing approaches, and  opens a speculative possibility that the Schroedinger equation might be valid only in classical reference frames, while being modified in truly quantum ones.    

\section{The basic idea and the setup}\label{Nelson}

Our basic idea is quite straightforward: If, in realistic approaches to quantum mechanics, a quantum particle performs a well-defined motion, can we treat it literally and define the corresponding reference frames and transformations between them? Imagine an external observer, observing a quantum evolution of two particles, one with a mass $M$ described by a wavefunction $\Psi(x,t)$ and the other with a mass $m$ described by $\psi(x,t)$ (we will consider here only pure states). Now we can use $M$ as a new reference frame and ask how the motion of $m$ looks from its perspective. Exactly like in fundamental classical mechanics. 

\begin{figure}[h]
\figOSID{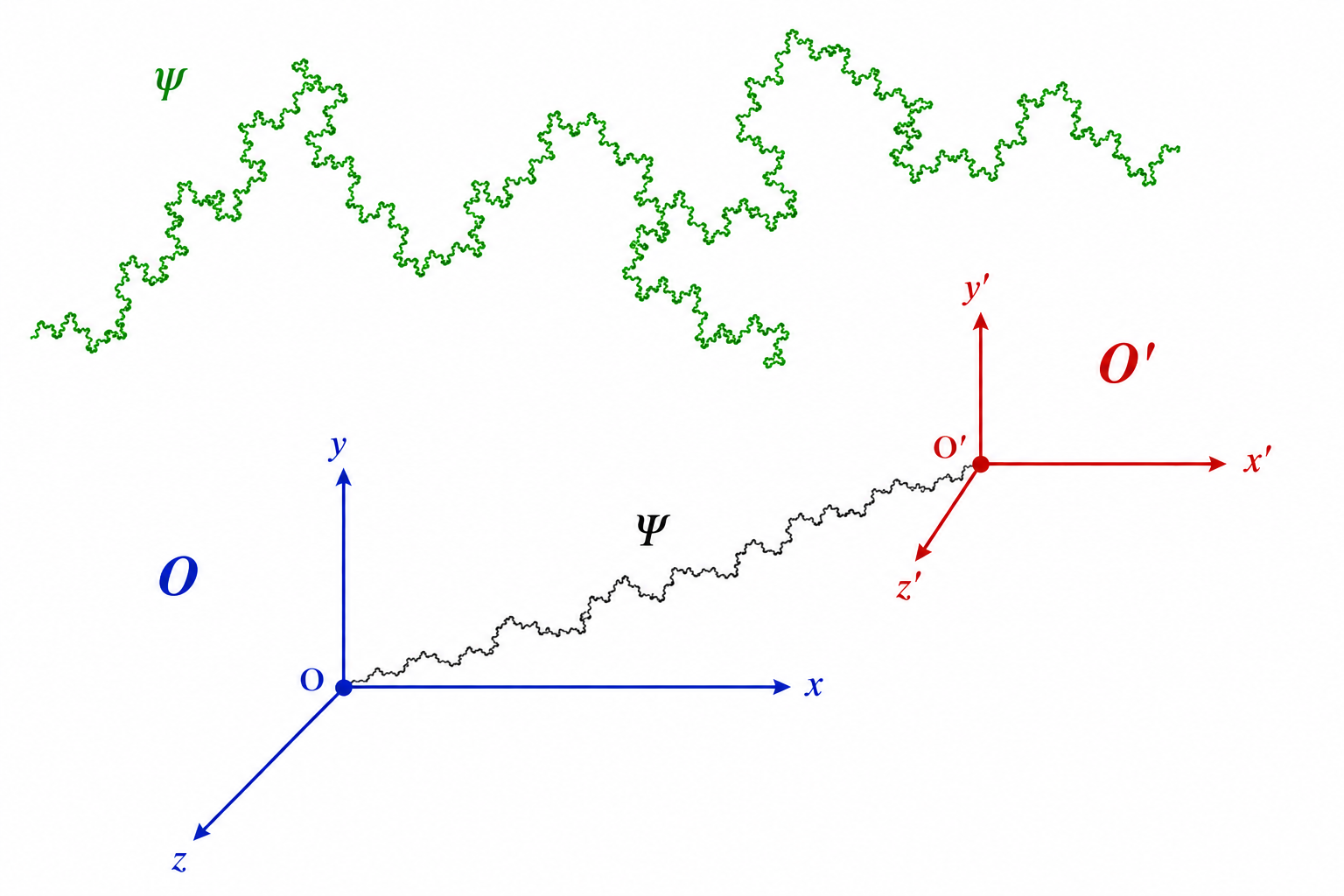}{height=50mm}
\caption{Schematic representation of the basic idea. The motion of mass $M$, derived from its wavefunction $\Psi$ is used to define a new reference frame $O'$ and describe a motion of the mass $m$.}
\end{figure}

Out of the realistic approaches, we will use the stochastic quantization introduced by E. Nelson \cite{Nelson, Nelson_book}, also known as Nelson mechanics. It has the advantage over the de Broglie-Bohm  theory  theory  that one (almost) recovers the Schr\"odinger equation (SE) from a set of assumptions about the motion rather than having to postulate it. We can use this feature to reconstruct the Schr\"odinger equation in the new reference frame. That is, we will consider the following steps:
\begin{align}
    & \text{SE for }M \text{ and }m \longrightarrow \text{Motion of }M \text{ and }m \longrightarrow \nonumber\\
    & \longrightarrow \text{Transform motion of $m$ into frame of $M$}
    \nonumber\\
    & \longrightarrow \text{Recover new SE for $m$} 
\end{align}
To be precise, one recovers only the Madelung equations, which by the famous Wallstrom objection \cite{Wallstrom} are not immediately equivalent to the Schr\"odinger equation, unless the vorticity of the probability current is quantized. We will leave this important issue apart, together with the obvious non-locality of the stochastic theory, as we are purely interested in predictions regarding transformations of the postulated motion and their consequences. 

We begin with a brief overview of stochastic quantization, without going into the mathematical details, referring the reader to, e.g., \cite{Nelson_book} for a detailed exposition. The central postulate of the theory is that motion is fundamentally and irreducibly stochastic, i.e. it is not a result of our ignorance like in the classical stochastic mechanics, but is some intrinsic property of Nature. The motion is assumed to be a  Markovian diffusion with a constant diffusion coefficient given by $\nu \equiv \hbar/(2m)$, i.e. it satisfies the Ito stochastic differential equation (SDE):
\begin{align}\label{dxt}
    d\bx_t = \bb(\bx_t,t) dt +\sqrt{\frac{\hbar}{m}}d\bw_t,
\end{align}
where $\bb(\bx,t)$ is the drift velocity field, assumed to be sufficiently regular, and $\bw_t$ is a Wiener process. Crucially, diffusions in general are not time symmetric and  it was a remarkably intuitive move by Nelson to postulate a weaker variant of time symmetry applicable to the stochastic framework: The backward (time-reversed) process $\bx_{-t}$ is required to satisfy the backward Ito equation:
\begin{align}\label{dx-t}
    d_*\bx_t = \bb_*(\bx_t,t) dt +\sqrt{\frac{\hbar}{m}}d\bw_{*t},
\end{align}
where $d_*f(t) \equiv f(t)-f(t-dt)$, $\bb_*(\bx,t)$ is the backward drift field, and $\bw_{*t}$ is the backward Wiener process. Since the trajectories are almost surely nowhere differentiable, at each point one can define two derivatives -- one forward  and one backward in time:
\begin{align}
    & D\bx (t) \equiv  \lim_{\delta t\to 0^+}\mathbb E_t\left[ \frac{\bx(t+\delta t)-\bx(t)}{\delta t}\bigg| \bx(t)=\bx\right] = \bb(\bx,t),\\
    & D_*\bx (t) \equiv  \lim_{\delta t\to 0^+}\mathbb E_t\left[ \frac{\bx(t)-\bx(t-\delta t)}{\delta t}\bigg| \bx(t)=\bx\right] = \bb_*(\bx,t).
\end{align}
In general, $D\bx (t) \ne D_*\bx (t)$ so the stochastic time symmetry postulate, which allows to define both derivatives, implies of course time asymmetry from the deterministic point of view. One can introduce at each point the following velocities:
\begin{align}
    & \bv \equiv \frac{\bb + \bb_*}{2},\label{v}\\
    & \bu \equiv \frac{\bb - \bb_*}{2},\label{u}
\end{align}
called the current and the osmotic velocities respectively. Osmotic velocity is the measure of the time asymmetry and remarkably can be calculated for Markovian processes e.g. from the Bayes theorem \cite{Nelson_book}:
\begin{align}\label{u formula}
    \bu (\bx,t) = \frac{\hbar}{2m} \nabla \log \varrho (\bx,t),
\end{align}
where $\varrho (\bx,t)$ is the probability density of the process. Combining the forward and backward Fokker-Planck equations, one obtains the continuity equation:
\begin{align}\label{cont}
    \partial_t\varrho +\nabla (\bv \varrho)=0,
\end{align}
justifying the name for $\bv$. 

The above constitutes the basic kinematical picture. The dynamics can be introduced by postulating the stochastic analog of the Newton's second law of dynamics
\begin{align}
    \frac{1}{2} (DD_*+D_*D) \bx_t= -\frac{1}{m}\nabla V(\bx_t,t),
\end{align}
where $V(\bx,t)$ is the potential acting on the particle. The central observation is that assuming additionally no bulk vorticity for $\bv$ whenever $\varrho >0$, i.e. the current flow is potential:
\begin{align}\label{vpotential}
    \bv(\bx,t)= \frac{1}{m}\nabla S (\bx,t),
\end{align}
one obtains the Quantum Hamilton-Jacobi equation for the potential $S$:
\begin{align}\label{QHJ}
    \partial_t S + \frac{|\nabla S|^2}{2m} +V - \frac{\hbar^2}{2m}\frac{\nabla \sqrt \varrho}{\sqrt \varrho} = 0.
\end{align}
Equations \eqref{cont}, \eqref{QHJ} constitute together the Madelung equations. From their solutions, one can construct a function:
\begin{align}\label{psi}
     \psi(\bx,t) \equiv \sqrt{\varrho (\bx,t)} \exp \left(\frac{i}{\hbar} S(\bx,t)\right),
\end{align}
satisfying formally SE with the potential $V$ but, as discussed by Wallstrom \cite{Wallstrom}, $\psi$ in general can be multivalued, unless the vorticity is quantized: $\oint \nabla S = 2\pi n\hbar$. Another problem of the theory is the explicit non-locality: For a system of $N$ particles, the above construction is repeated in the configuration space, assuming independent Wiener noises. But as a result, the configurational stochastic process depends on the instantaneous positions of all particles, which in turn can lead to an instantaneous influence between particles' motions \cite{Nelson_book} when the particles interact or are entangled initially. While Nelson in his argument confuses directly observable and 'hidden' variables (same mistake repeated in \cite{WernerKiukas}), non-locality is in our view not surprising in non-relativistic quantum mechanics, which is formulated in a configuration space, with instantaneous interactions, and has as its limit non-relativistic Hamilton-Jacobi theory, Wallstrom objection is more serious. As a final remark, there is a beautiful derivation of the stochastic dynamics, without the somewhat ad hoc assumption \eqref{vpotential}, based on a stochastic version of the Hamilton's principle of least action. This provides a remarkable conceptual continuity between the quantum and classical mechanics, but there are two different stochastic actions, by Yasue \cite{Yasue} and by Guerra and Morato \cite{GuerraMorato}, and it is unclear which of them should be chosen.
But as mentioned, we will not address those important problems here, concentrating on what are the theory's predictions regarding reference frames. We are leaving mathematical precision to be polished at some later time, concentrating on conceptual, physical predictions.

\section{Change of a reference frame -- Stochastic push-forward}

Let us assume that the particle of interest of mass $m$ is described with respect to some external observer $O$ (the proverbial 'us') by the SE with a potential $V$:
\begin{align}
    i\hbar \partial_t\psi (\bx,t) = -\frac{\hbar^2}{2m} \Delta_{\bx} \psi (\bx,t) +V(\bx,t) \psi (\bx,t).
\end{align}
By the stochastic postulate, to each solution there corresponds a diffusion \eqref{dxt}, \eqref{dx-t} with the forward velocity defined using \eqref{psi}, \eqref{vpotential}, \eqref{u formula}, \eqref{u}, and \eqref{u}: 
\begin{align}\label{bviapsi}
    \bb (\bx,t)\equiv \frac{1}{m} \nabla_{\bx} S (\bx,t) + \frac{\hbar}{2m} \nabla_{\bx}\log\varrho (\bx,t), 
\end{align}
where of course $\varrho = |\psi|^2$ and $S=-i\hbar\arg \psi$. Similarly, in the same external reference frame $O$, we consider another particle of mass $M$ described by its own SE:
\begin{align}\label{SEM}
    i\hbar \partial_t\Psi(\bX,t) = -\frac{\hbar^2}{2M} \Delta_{\bX} \Psi (\bX,t),
\end{align}
which want to serve as a new reference frame $O'$. We assumed this particle to be free $V=0$ in order to mimic Galilean transformations, i.e. that the relative motion between the frames $O$ and $O'$ is a free motion, with no forces acting. In particular, the particles $m$ and $M$ do not interact with each other and are uncorrelated. Solutions of \eqref{SEM} define their own probability densities $\varrho_0$, phases $S_0$, and the diffusion
\begin{align}\label{dXt}
    d\bX_t = \bb_0(\bX_t,t)+\sqrt{\frac{\hbar}{M}}d\bW_t.
\end{align}
Following the multiparticle theory construction, we assume the processes $\bw_t$ and $\bW_t$ to be independent. 

We now  ask how does the process of interest $\bx_t$ look like from the frame $O'$ defined by the reference process $\bX_t$. To answer this, we use the theory of stochastic flows of diffeomorphisms due to Kunita \cite{Kunita_book}. We define a stochastic map $\varphi_t$ associated with the reference process \eqref{dXt} via the same formula as one defines the flow of a vector field:
\begin{align}
    \varphi_t(\bx) \equiv \bX_t \big|_{\bX_0=\bx},
\end{align}
where on the right hand side is a stochastic trajectory which for $t=0$ starts at $\bx$. Under suitable conditions, this is a diffeomorphism for each realization of the noise. The map satisfies the following Ito SDE, which follows immediately from the definition and \eqref{dXt}:
\begin{align}
    d\varphi_t(\bx) = \bb_0(\varphi_t(\bx),t) + \sqrt{\frac{\hbar}{M}}d\bW_t. 
\end{align}
We now transform the process of interest to the new frame via $\varphi_t$ and define:
\begin{align}\label{y}
    \by_t \equiv \varphi_t(\bx_t).
\end{align}
This is a stochastic process with the associated probability density
\begin{align}
    \tilde \varrho (\by, t) = \left|\det \nabla \varphi^{-1}_t(\varphi^{-1}_t(\by,t)\right| \varrho( \varphi^{-1}_t(\by),t),\label{tilderho}
\end{align}
which follows form the usual transformation law of densities under diffeomorphisms. 

The key question is now if the transformed process \eqref{y} is Nelsonian, in particular: i) is the diffusion matrix constant; ii) is the current velocity potential. To answer those, we first find the SDE satisfied by $\by_t$. By the Kunito-Ito-Wentzell formula we obtain (actually the Ito-Wentzell formula is enough as the processes $\bw_t$, $\bW_t$ are independent):
\begin{align}
    & dy^j_t=\tilde b^j(\by_t,t)dt+ \sqrt{\frac{\hbar}{M}}dW^j_t \label{dyt}
    + \sqrt{\frac{\hbar}{m}}\partial_k \varphi^j_t(\bx_t) dw^k_t,\\
    & \tilde b^j(\by_t,t)\equiv b^j_0(\by_t,t) + b^k(\bx_t,t) \partial_k \varphi^j_t(\bx_t) + \frac{1}{2}\Delta_{\bx}  \varphi^j_t(\bx_t). \label{tildeb}
\end{align}
Here, the indices $j,k,\dots =1,2,3$ denote the spatial coordinates, $\partial_k = \partial/\partial x^k$, and we use the Einstein summation convention (we sum over the repeated indices). An extra care must be taken regarding the processes at which each term above is evaluated. There is a mix of the transformed process $\by_t$ and the original one $\bx_t$, which follows from the application of the Ito-Wenztell formula. However, $\bx_t$ above is just a shorthand for and should be understood as $\bx_t= \varphi^{-1}_t(\by_t)$. We can now check when \eqref{dyt} has a constant diffusion matrix. For that the covariances must satisfy 
\begin{align}\label{transf cov}
    \sigma^{ij}\equiv \mathbb E_t \left[dy^j_t dy^k_t\right]= \frac{\hbar}{M}\delta^{jk} + \frac{\hbar}{m}[\partial_i \varphi^j_t(\bx_t)][\partial_i \varphi^k_t(\bx_t)] \overset{!}{=} \frac{\hbar}{\mu_t} \delta^{jk} 
\end{align}
for some effective mass $\mu_t>0$, which is satisfied if and only if 
\begin{align} \label{const diff}
    (\nabla \varphi)^T \nabla \varphi =\lambda_t \bf 1,
\end{align}
where we introduced $\lambda_t \equiv m(1/M-1/\mu_t)$. Obviously, $\mu_t$ must be such that $\lambda_t>0$. Condition \eqref{const diff} puts a severe restriction on the map $\varphi_t$ -- the only possible transformations are stochastic affine motions and dilations by $\sqrt{\lambda_t}$:
\begin{align}\label{affine}
    \varphi(\bx)=\frac{1}{\sqrt{\lambda_t}}R_t\bx + \ba_t,
\end{align}
where $R_t$ is a stochastic rotation matrix (an $O(3)$-valued stochastic process) and $\ba_t$ describes a stochastic translation. We already see that applying the usual mechanical analogies to the stochastic picture runs into trouble. Nevertheless, let us analyze the second condition -- potentiality of the probability flow. The pushed-forward current velocity reads:
\begin{align}
    &\tilde \bv(\by,t) =\tilde \bb - \frac{\hbar}{2\mu_t}\nabla_{\by}\log\tilde\varrho = \bb_0(\by, t) + 
    \frac{1}{\sqrt{\lambda_t}}R_t\bb(\bx,t) - \frac{\hbar}{2\mu_t}\nabla_{\by}\log\tilde\varrho (\by,t)=\\
& \frac{1}{M}\nabla_{\by}\left(S_0 +\frac{\hbar}{2}\log\varrho_0\right) - \frac{\hbar}{2\mu_t}\nabla_{\by}\log\tilde\varrho + 
    \frac{1}{M\sqrt{\lambda_t}}R_t\nabla_{\bx} 
    \left(S(\bx,t) +\frac{\hbar}{2}\log\varrho(\bx,t)\right),\label{tildev}
\end{align}
where we first used the relationship between the current velocity and the forward drift, obtained from \eqref{v}, \eqref{u} with the help of \eqref{u formula}, then \eqref{tildeb} together with the solution \eqref{affine}, noting that $\Delta\varphi_t=0$, and finally the expression \eqref{bviapsi} for the forward drift via the wavefunction components. The first two terms above are gradients as required but the last term in general is not as the simple chain rule shows:
\begin{align}
    R_t\nabla_{\bx}f(\bx) = R_t (\nabla \varphi_t) \nabla_{\by}f(R_t^T(\by-\ba_t)) = R_t^2 \nabla_{\by}f(R_t^T(\by-\ba_t)),\label{R2}
\end{align}
where we inverted \eqref{affine}, setting $\lambda_t=1$ for simplicity. If the matrix $R_t^2$ is not proportional to identity, the pushed forward current velocity field \eqref{tildev} is not potential. Summarizing, transforming one Nelsonian process with another in general does not produce a Nelsonian process. Nevertheless there is a simple case when this happens.

\section{Gaussian example}
Let us assume that the reference evolution \eqref{SEM} starts as a Gaussian wavepacket:
\begin{align}
    \Psi(\bX,0) = \frac{1}{(2\pi\sigma^2)^{3/4}}
    \exp\left[ -\frac{\bX^2}{4\sigma^2}+i\frac{\bP_0\bX}{\hbar}\right],
\end{align}
with some initial spread $\sigma$ and momentum $\bP_0$. It is easy then to find the evolution $\Psi(\bX,t)$ and the corresponding diffusion process (see e.g. \cite{Nelson_book}):
\begin{align}
    & \bb_0(\bX,t)=\frac{\bP_0}{M}-\alpha\frac{1- \alpha t}{1+\alpha^2t^2}(\bX-\bQ_t),\\
    & \alpha\equiv \frac{\hbar}{2M\sigma^2}, \ 
    \ \bQ_t\equiv \frac{\bP_0}{M}t.
\end{align}
The corresponding stochastic flow $\varphi_t$ thus satisfies the following Ito SDE:
\begin{align}
    d(\varphi_t-\bQ_t) = -\alpha\frac{1- \alpha t}{1+\alpha^2t^2}(\varphi_t-\bQ_t) dt+ \sqrt{\frac{\hbar}{M}} d\bW_t,
\end{align}
which can be solved:
\begin{align}
    & \varphi_t(\bx)=r_t\bx +\ba_t,\label{gaussphi}\\
    & r_t\equiv \sqrt{1+\alpha^2t^2}e^{-\arctan(\alpha t)}, \ \ \ba_t\equiv \bQ_t + \sqrt{\frac{\hbar}{M}} r_t \int_0^t r_s^{-1} d\bW_s. 
\end{align}
We see that the solution is of the form \eqref{const diff} with no rotation ($R_t=\bf 1$) and just the stochastic translation $\ba_t$ and dilation given by $r_t$, which gives the effective, time-dependent mass:
\begin{align}
    \frac{1}{\mu_t}=\frac{1}{M}+\frac{r_t^2}{m}.
\end{align}
The form \eqref{const diff} with no rotation implies by \eqref{R2} that the pushed forward current velocity is potential and hence  the  pushed forward process of interest $\by_t=\varphi_t(\bx_t)$ is Nelsonian and we can ask how does its SE look like. The potential for $\tilde \bv (\by,t)=(1/\mu_t)\nabla_{\by}\tilde S(\by,t)$ reads
\begin{align}
    &\tilde S(\by,t) = \mu_t\left[ \frac{S_0(\by,t)}{M}+\frac{\hbar}{2M}\log\varrho_0(\by,t)\right]\label{Msector}\\
    &+ \mu_tr_t^2 \frac{S(\bx,t)}{m} + \frac{\hbar}{2}\left(\frac{\mu_tr_t^2}{m}
    -\frac{1}{r_t^3}\right)\log\varrho(\bx,t),\label{msector}
\end{align}
which follows directly from \eqref{tildev} and \eqref{gaussphi} and $S_0$, $\varrho_0$ are just the polar components of the Gaussian solution $\Psi_t$. The above expression has two parts -- one \eqref{Msector} depending solely on the reference process, and the second \eqref{msector}, containing the pushed forward parameters of the process of interest. We recall that in \eqref{msector}, $\bx$ should be understood as $\bx=(\by-\ba_t)/r_t$ and thus the potential $\tilde S (\by,t)$ is itself a stochastic process in time due to the presence of the stochastic translation $\ba_t$ and similarly the pushed forward density given by \eqref{tilderho}, 
\begin{align}\label{tilderhogauss}
\tilde\varrho (\by,t)=\frac{1}{r_t}\varrho(\varphi_t^{-1}
(\by),t), 
\end{align}
is also stochastic.

We will now reconstruct the SE in the reference frame defined by $\Psi(\bX,t)$ by following the Nelson steps, outlined in Section ~\ref{Nelson}, with a modification arising from the stochastic nature of the time dependence of the potential \eqref{Msector}, \eqref{msector}. We will do it in two steps. Let us first artificially fix $\ba_t$ to be deterministic. Then the standard Nelson procedure gives, modulo the Wallstrom objection, a  wavefunction of the pushed forward process
$\tilde \psi \equiv \sqrt{\tilde \varrho}\exp(-i/\hbar\tilde S)$, which satisfies SE:
\begin{align}\label{mSE'}
    i\hbar\partial_t \tilde \psi(\by,t)=-\frac{\hbar^2}{2\mu_t}\Delta_{\by} \tilde \psi(\by,t) +\tilde V(\by, t) \tilde \psi(\by,t).
\end{align}
The effective potential $\tilde V$ is determined by formally solving the Quantum-Hamilton-Jacobi equation \eqref{QHJ} for the given $\tilde S$ and $\tilde \varrho$:
\begin{align}
    & \tilde V (\by,t) = -\partial_t\tilde S - \frac{1}{2\mu_t}
    |\nabla_{\by}\tilde S|^2 +\frac{\hbar^2}{2\mu_t}
    \frac{\Delta_\by\sqrt{\tilde \varrho}}{\sqrt{\tilde \varrho}}\label{tildeV1}\\
    & \equiv \frac{\mu_tr_t}{m} V\left(\frac{\by-\ba_t}{r_t},t\right) +V_{int}(\by,t),\label{tildeV2}
\end{align}
where $\tilde S$ is given by \eqref{Msector},\eqref{msector} and $\tilde \varrho$ by \eqref{tilderhogauss}. Above, we managed to factored out from the hopelessly complicated expression \eqref{tildeV1}
the pushed forward and rescaled original potential $V$, defining the remainder as the interaction potential $V_{int}$.

In the second step of the SE derivation, we substitute the time derivative in \eqref{mSE'} by the Ito derivative. For that we need the SDE for $\ba_t$, which is easily obtained from the definition:
\begin{align}
    d\ba_t=\pmb{\beta}(\ba_t,t)dt+\sqrt{\frac{\hbar}{M}} d\bW_t, \ \ 
    \pmb{\beta}(\ba_t,t)\equiv \frac{\bP_0}{M}+\frac{\dot r_t}{r_t}(\ba_t-\bQ_t).\label{dat}
\end{align}
We then apply the Ito formula to $\tilde \psi(\by,\ba_t,t)$ but paying close attention to which variables are differentiated: $\ba_t$ appears only in the $m$-dependent sector \eqref{msector} and only through $\bx=\varphi_t^{-1}=(\by-\ba_t)/r_t$. Thus, using the elementary chain rule, we have that $\nabla_\ba = -\nabla^{(m)}_\bx$, where the superscript $m$ means the differentiation w.r.t $\bx$ only in the $m$-sector \eqref{msector} (as only there we have the $\ba_t$).
This finally gives the desired SE in the new frame: 
\begin{align}
    & i\hbar d\tilde \psi(\by,t)=\left[-\frac{\hbar^2}{2\mu_t}\Delta_{\by}  +\tilde V(\by, t) - \frac{i\hbar}{r_t} \pmb\beta\nabla^{(m)}_\bx + \frac{i\hbar^2}{2Mr_t^2}\Delta^{(m)}_\bx \right]\tilde \psi(\by,t) dt\label{final1}\\
    & -i\hbar \sqrt{\frac{\hbar}{Mr_t^2}}\nabla_\bx
    \tilde \psi(\by,t) d\bW_t. \label{final1'}
\end{align}
It is inevitably a stochastic SE (SSE) due to the stochastic character of the push forward map $(\varphi_t^{-1})^*$. It also contains a non-Hermitian term $i\Delta^{(m)}_\bx$ arising from the Ito correction and needed for the conservation of probability in SSE since $\langle d\tilde \psi|d\tilde \psi\rangle$ is non-vanishing. It can be nevertheless eliminated by changing from Ito to Stratonovich SDE. The derivatives $\nabla^{(m)}_\bx$, which by definition act only on the $m$-dependent sector \eqref{msector}, can be also reinterpreted in terms of the pushed forward momentum operator for the particle of interest. Indeed, since $\nabla_\by=(\partial \bx/\partial \by)\nabla_\bx = (1/r_t) \nabla_\bx $, we can write $-i\hbar (1/r_t) \nabla^{(m)}_\bx = -i\hbar \nabla^{(m)}_\by = \tilde \bp^{(m)}$ where the latter is the push forward of the particle's momentum to the new frame. It is not the full momentum as it acts by construction only at the $m$-sector. Taking above into account, we can write a cleaner-looking, Stratonovich version of our SSE:
\begin{align}
    & i\hbar d\tilde \psi(\by,t)=\left[-\frac{\hbar^2}{2\mu_t}\Delta_{\by}  +\tilde V(\by, t) +\pmb\beta\tilde \bp^{(m)} \right]\tilde \psi(\by,t) dt \label{final2}\\
    & +\sqrt{\frac{\hbar}{M}}\tilde \bp^{(m)} \tilde \psi(\by,t) \circ d\bW_t. \label{final2'}
\end{align}
This is the desired final equation, showing an example of how the evolution of one wavefunction looks like from a perspective of another, of course under all the assumptions we have made in the process, starting from the basic idea of using Nelson processes and their push-forwards. Some comments are in order. First, is a more complicated and rich evolution than one obtained by simply pushing forward the wavefunction $\psi(\bx,t)$ to the stochastic frame via $(\varphi_t^{-1})^*$, i.e. $\tilde\psi(\by,t) \equiv \psi(\varphi_t^{-1}(\by),t)$.  The latter is just an ordinary Schroedinger theory in a random or 'shaking' frame e.g. on a vibration table. In contrast, equations \eqref{final2}, \eqref{final2'} contain a complicated effective dynamical coupling, or intermodulation, between the reference system and the system of interest, contained in $\tilde V$ of \eqref{tildeV1}, although we assumed no physical interaction and no initial correlation between the systems. Nevertheless, $\tilde V$ contains the traces of the reference state  $\Psi$ dynamics in form of the $M$-sectors (cf. \eqref{Msector}). There is also a time-dependent  length-scale and, more interestingly, effective mass rescaling, controlled by the spread $r_t$ of the reference process. Second, we stress that the above dynamics was obtained under very special conditions of a free, Gaussian evolution of the reference system. Departing from that and considering e.g. a physically extincting possibility of a superposition of two Gaussian packets immediately runs into a problem of non-Nelsonian nature of transformed processes, so there is a apriori no SE, even ignoring the Wallstrom objection. We will comment on that in the Final Remarks.

\section{GKSL equation for the Gaussian case}

One can ask what is the master equation, corresponding to the SSE \eqref{final2}, \eqref{final2'}. Following the standard procedure, one can define the averaged state:
\begin{align}
    \bar\rho(t) \equiv \mathbb E_{\varphi_t} \ket{\tilde \psi(t)} \bra{\tilde \psi(t)},
\end{align}
but the resulting evolution is unfortunately not closed:
\begin{align}
    \partial_t\bar\rho =-\frac{i}{\hbar}  \mathbb E_{\varphi_t} 
    \left[\tilde H + \pmb\beta\tilde \bp^{(m)},\ket{\tilde \psi(t)} \bra{\tilde \psi(t)}\right] 
    -\frac{1}{2\hbar M} \sum_j \left[\tilde p^{(m)}_j,[\tilde p^{(m)}_j,\bar\rho]\right].
\end{align}
The reason is that $\tilde H \equiv -\hbar^2/(2\mu_t)\Delta_{\by}  +\tilde V(\by, t)$ contains the stochastic term, the translation $\ba_t$, in the $m$-sector of $\tilde V$ e.g. in \eqref{tildeV2} (cf. \eqref{tildeV1} \eqref{tilderhogauss}, \eqref{msector}), and thus the average cannot be in general split between the Hamiltonian and the state. In the situations where this can be done to a good approximation, which require some sort of Markovianity assumption, the resulting GKSL equation reads:
\begin{align}
    \partial_t\bar\rho =-\frac{i}{\hbar}   
    \left[  -\frac{\hbar^2}{2\mu_t}\Delta_{\by} + \tilde V_{eff}+ \frac{1}{M}\bP_0\tilde \bp^{(m)},\bar\rho\right] 
    -\frac{1}{2\hbar M} \sum_j \left[\tilde p^{(m)}_j,[\tilde p^{(m)}_j,\bar\rho]\right],
\end{align}
where $\tilde V_{eff} \equiv \mathbb E_{\varphi_t} \tilde V$ and we used $\mathbb E_{\varphi_t} \pmb\beta = \bP_0/M$, which follows from \eqref{dat}. In any case, the dissipation term closes exactly and we see an effective decoherence in the pushed forward momentum of the system in question $\tilde\bp^{(m)}$. It can be understood as follows: The reference process is a source of random  translations whose generators are the system's momenta, hence the coupling to the noise is through the momenta, as it is clear from \eqref{final1'} or \eqref{final2'}.

\section{Final remarks}
In a search for i) truly quantum and ii) universal definition of reference frames in quantum mechanics, we presented a radically new approach, based on the stochastic quantization idea of E. Nelson. Following it, one can associate with every wavefunction (a solution of the Schroedinger equation) certain Markovian stochastic process. Setting aside all known objections to the stochastic quantization, we treated this hypothetical process literally, like one would do in classical mechanics, and associated a stochastic reference frame with it. We then asked how does a given quantum evolution look like from the perspective of this frame, defined by another, reference, evolution? Using  stochastic flows od diffeomorphisms as a tool, we found that in general the transformed process will not lead to Schroedinger equation, unless a set of restrictive conditions on the reference evolution is satisfied. One example of the latter is a freely evolving Gaussian packet. We found the resulting stochastic Schroedinger equation, which shows a complicated structure of interaction, or rather intermodulation, between both quantum evolutions. Somewhat pictorially, this is like a wavefunction over a wavefunction. We obtained under additional assumptions, the corresponding GKSL equation, exhibiting momentum basis decoherence due to the random kicks in space, originating from the reference process. 

The fact that the stochastic change of frame produces Shcroedinger equation (setting aside the Wallstrom objection) only for very special reference states, leaves us basically with two possibilities:\\
\\
1) One cannot treat the stochastic motion literally and use it as a mechanical reference frame. But that puts into doubt the whole idea of explaining/deriving quantum evolution as a manifestation of the underlying, classical-like stochastic motion. Thus, our findings can be treated as one more serious objection, apart from non-locality and the Wallstrom objection, to the stochastic idea.\\
\\
2) The evolution from a quantum reference frame perspective (in the above sense) is different from the Schroedinger equation. The latter is true only in classical reference frames (defined e.g. via the large refrence mass limit $M\to \infty$). For example, a non-constant diffusion matrix $\sigma^{ij}(\bx, t)$ in the transformed frame \eqref{transf cov} will lead to appearance of additional terms in the reconstructed Schroedinger equation, arising from spatial and temporal derivatives of $\sigma^{ij}$. One can then consider several generalizations of our scenario: a) reference evolution given by superpositions of freely evolving localized packets; b) non-free reference motions -- non-inertial frames; c) interaction and/or entanglement between the evolution of interest and the reference one; d) derivation using the stochastic action principle. 
Obviously, this options leaves us with a question of how to interpret and ultimately falsify the modified Schroedinger equation.

\section*{Acknowledgements}
The core of the work was created during a deep, lasting session with Open AI ChatGPT 5.6 model. The author conceptualized the idea and the individual steps, prompting slowly the model. Remarkably, the model not only preformed the calculations, but also offered an unsolicited and surprisingly accurate insight into the work and came up with certain ideas that the author did not notice initially. E.g. it clearly traced and separated  all the variables (old and new) appearing in the calculations and differentiations, proposed the method of recovering the effective potential $\tilde V$ in \eqref{tildeV1}, and proposed the pushed forward momentum interpretation of $\nabla^{(m)}_\bx$.
All the calculations and ideas were re-cheked and confirmed by the author and I take the full responsibility for the work. The manuscript was written solely by the author, without any use of AI.

The author acknowledges the financial support of  National Science Cen-
tre (NCN) through the QuantEra project QuCABOoSE
2023/05/Y/ST2/00139 and the Preludium Bis project 2023/50/O/ST2/00630.

\end{document}